\documentclass[10pt]{article}

\usepackage[a4paper,margin=2.3cm]{geometry}
\usepackage{graphicx}
\usepackage{amsmath}
\usepackage{booktabs}
\usepackage{array}
\usepackage[font=small,labelfont=bf,labelsep=period]{caption}
\usepackage{float}
\usepackage{placeins}
\usepackage{needspace}
\usepackage{xcolor}
\usepackage[hidelinks]{hyperref}

\colorlet{fitink}{black}
\newcommand{\fitrevision}[1]{\textcolor{fitink}{#1}}
\graphicspath{{fig/}}
\hypersetup{
  pdftitle={AI Scaling as a Diagnostic Approach for Scientific Data Analysis},
  pdfauthor={Yuexin Wang, Manlin Chang, Chao Yang, Yongfeng Zhu, Hengkui Wu, Manqi Ruan}
}

\title{AI Scaling as a Diagnostic Approach for Scientific Data Analysis}
\author{Yuexin Wang\textsuperscript{1,2}, Manlin Chang\textsuperscript{1,3},
        Chao Yang\textsuperscript{1,3},\\
        Yongfeng Zhu\textsuperscript{1,3},
        Hengkui Wu\textsuperscript{4,}\footnotemark[2]%
        \footnotetext[2]{Hengkui Wu
        (\href{mailto:hkwu@ssymmetry.com}{\texttt{hkwu@ssymmetry.com}}).},
        and Manqi Ruan\textsuperscript{1,3,}\thanks{Corresponding author
        (\href{mailto:ruanmq@ihep.ac.cn}{\texttt{ruanmq@ihep.ac.cn}}).}}
\newcommand{\affiliations}{%
  \textsuperscript{1}Institute of High Energy Physics, Chinese Academy of Sciences, Beijing 100049, China\\
  \textsuperscript{2}China Spallation Neutron Source Science Center, Dongguan 523803, China\\
  \textsuperscript{3}University of Chinese Academy of Sciences, Beijing 100049, China\\
  \textsuperscript{4}Supersymmetry Technologies, Shanghai 200000, China}
\date{}

\makeatletter
\renewcommand{\@maketitle}{%
  \begingroup
    \centering
    \setlength{\parskip}{0pt}%
    {\LARGE \@title\par}
    \vspace{0.9em}
    {\large \@author\par}
    \vspace{0.65em}
    {\small \affiliations\par}
  \endgroup
  \vspace{0.5em}}
\makeatother

\begin{document}
\maketitle

\begin{abstract}
Artificial intelligence (AI) is transforming fundamental scientific research, in part by enabling researchers to extract physical information from experimental data more effectively.
We report how AI performance scales with training sample size and the number of training epochs across six benchmark tasks in cosmic-ray and particle physics.
We find that a sigmoidal function describes this scaling behavior well, capturing the emergence and eventual saturation of nontrivial performance.
Depending on the task and model architecture, substantial gains often occur with tens to a few thousand training examples.
The onset of saturation depends on the task, metric, and model, and some curves begin to flatten only at $10^5$--$10^6$ training examples.
These observations suggest that AI scaling can help monitor, diagnose, and interpret model behavior while offering insight into the physical information accessible to models in each task.
\end{abstract}

\section{Introduction}

Artificial intelligence (AI) and machine learning (ML) are increasingly used in fundamental-physics research to extract scientifically meaningful information from complex experimental or simulated data~\cite{carleo,radovic}.
Applications range from identifying particles and events to associating decay products and estimating continuous observables.
We use \emph{AI scaling} to describe how performance varies with the number of training examples $N$ or the number of epochs $T$. One epoch is a pass through the training sample.
A \emph{learning curve} traces one performance metric as a function of $N$ or $T$.
Model performance, however, is often summarized by a single optimized metric such as accuracy, misidentification rate, or resolution.
Such a final number is useful for comparison, but it does not reveal how performance gains emerge as training statistics or epochs increase, which errors remain scientifically important, or what limits further progress.

Astrophysics and particle physics provide a valuable testbed for studying AI behavior.
Both infer unobserved particles and interactions from large samples of detector measurements.
Detector signals are correlated within particle showers, the cascades produced as particles traverse matter, and within jets, the collimated sprays of hadrons produced by quarks and gluons.
AI can combine this information beyond a small set of hand-designed observables~\cite{particlenet,part,holistic}.
Simulation provides labeled samples, while well-defined physics observables and established reconstruction methods provide concrete criteria and baselines for evaluating model performance.

Learning curves can take several forms, including nonmonotonic ones~\cite{viering}.
Studies of language models~\cite{kaplan} and jet tagging~\cite{vigl,vigl-hep} have examined how predictive performance varies with the data and computing resources available for training.
In top tagging, Batson and Kahn~\cite{batson} found that the binary cross-entropy on the test set followed a power law in training sample size, with an exponent that depended on the classifier.
Wu et al.~\cite{bbt} reported S-shaped learning curves for flavor-tagging efficiency and charge-flip rate in jet origin identification.
On a logarithmic sample-size axis, many of our curves trace an S shape.
We call the region where gains accelerate the \emph{onset of rapid improvement} and the region where gains diminish the \emph{approach to saturation}.
These ranges depend on the task, metric, and architecture.
This pattern provides a common framework for comparing how learning develops across tasks.

Our central proposition is that \emph{scaling diagnoses how effectively AI extracts the information required by a scientific task}.
Physics defines the relevant observable, while its learning trajectory indicates when that information becomes usable and which distinctions or associations remain difficult.
The emergence of performance gains and the subsequent slope reveal the data requirements and the benefit of additional training samples.
Residual errors motivate focused studies of the input information, architecture, and physics ambiguity.
Following multiple metrics, failure modes, or training epochs therefore connects the scientific question, the available data, and the learning algorithm more directly than a single final score.

\Needspace{9\baselineskip}
We study six examples from astrophysics and particle physics, organized by the type of inference.
Classification assigns a label to a shower, an event, or a jet. Our three tasks identify the primary particle that initiated an air shower, the decay channel of a Higgs boson, and the quark or gluon that initiated a jet.
Grouping identifies particles that share a parent. We partition an event between two parent bosons and pair photons from neutral-pion decays.
Regression estimates a continuous quantity, here the energy of an incident hadron.
Each example connects a physics question to an experimental realization, an AI task, and the diagnostic information in its scaling curves.
Together they show how physics can help interpret AI behavior and how learning trajectories can expose unresolved aspects of a physics analysis.

\section{Classification}

\subsection{Gamma--hadron identification}

Gamma--hadron identification determines whether a gamma ray or a hadron initiated an atmospheric particle shower.
Cosmic-ray physics asks how the Universe accelerates particles to extreme energies and how these particles propagate through space.
Answering these questions reveals how energetic astrophysical sources transfer energy to particles and their surroundings, under conditions beyond those accessible in terrestrial accelerators.
Charged cosmic rays are deflected by magnetic fields, so their arrival directions generally do not identify their sources.
Gamma rays provide complementary information: their directions can trace regions of particle acceleration and interaction, while their energy spectra help constrain the underlying processes~\cite{gamma-review}.
Extracting these signals requires distinguishing gamma rays from the much larger charged-cosmic-ray background.
This separation is central to discovering faint sources and measuring their spectra.

\begin{figure}[!htbp]
\centering
\includegraphics[width=0.83\textwidth]{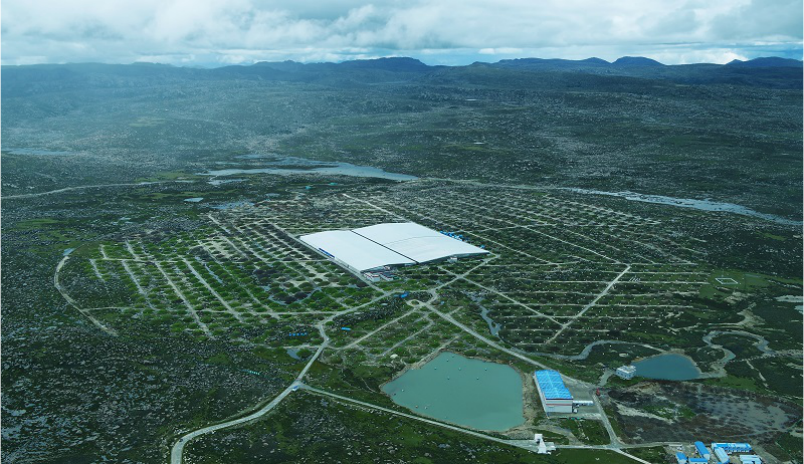}
\caption{Aerial view of LHAASO in 2021. The detector array samples the spatial distribution and particle content of extensive air showers. Photograph courtesy of IHEP, Chinese Academy of Sciences~\cite{lhaaso-photo}.}
\label{fig:lhaaso-display}
\end{figure}

The Large High Altitude Air Shower Observatory (LHAASO) is a ground-based observatory near Daocheng, China, designed to investigate the origin and acceleration of cosmic rays through measurements of cosmic rays and gamma rays (Figure~\ref{fig:lhaaso-display})~\cite{lhaaso-instrument}.
Its combination of a square-kilometer particle array, water-Cherenkov detectors, and wide-field Cherenkov telescopes links gamma-ray astronomy with measurements of charged cosmic rays.
For gamma-ray observations, a distinctive strength is the combination of a large collection area, a wide field of view, and extensive muon detection, making it particularly powerful for surveys above $100$~TeV~\cite{lhaaso-km2a}.
Its detection of photons up to 1.4~PeV from Galactic sources helped establish PeV gamma-ray astronomy~\cite{lhaaso-pev}.
The incoming particles produce atmospheric showers, whose composition provides the basis for background rejection: gamma-induced showers are predominantly electromagnetic, whereas hadronic showers generally contain more muons.
The Kilometer Square Array (KM2A) measures these components with electromagnetic detectors (EDs) and muon detectors (MDs)~\cite{lhaaso-km2a}.
Our benchmark tests gamma--proton separation using these detector signals, especially the rare proton showers that resemble gamma rays and limit source sensitivity.

ParticleNet is a neural network that represents a set of particles or detector hits as a point cloud and learns correlations within local groups of points~\cite{particlenet}.
Our dual-stream classifier uses one ParticleNet stream for the ED hits and another for the MD hits, combining their outputs into a shower-level score~\cite{lhaaso-ml}.

\begin{figure}[!htbp]
\centering
\includegraphics[width=\textwidth]{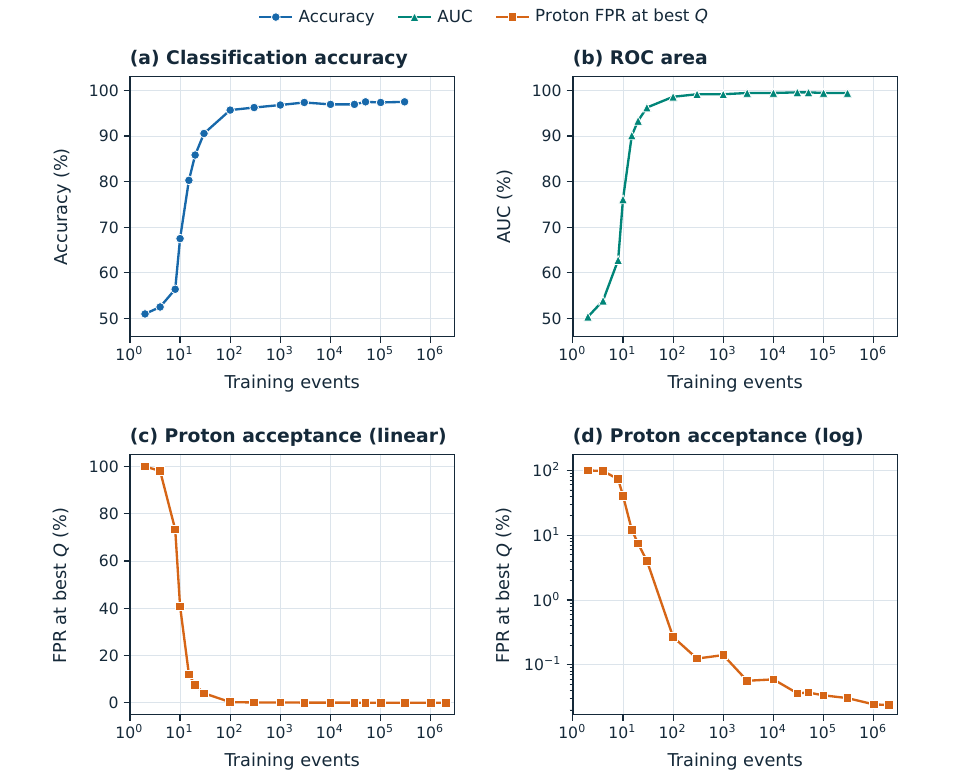}
\caption{Gamma--proton separation at LHAASO-KM2A. All three training-size scans are original to this work. The upper panels show accuracy and AUC. The lower panels show the same proton false-positive rate at the best-$Q$ threshold on linear and logarithmic scales. Figure~2 of Ref.~\cite{lhaaso-ml} describes the classifier architecture.}
\label{fig:lhaaso}
\end{figure}

Accuracy is the fraction of correctly classified showers. At a given score threshold, the gamma efficiency $\epsilon_\gamma$ and proton false-positive rate (FPR) $\epsilon_p$ are the fractions of gamma and proton showers, respectively, classified as gamma rays.
The receiver operating characteristic curve plots $\epsilon_\gamma$ against $\epsilon_p$ as the threshold varies. The area under this curve (AUC) summarizes discrimination across thresholds~\cite{roc}.
To choose an operating point, we use the quality factor
\begin{equation}
 Q=\frac{\epsilon_\gamma}{\sqrt{\epsilon_p}} .
\end{equation}
For a background-dominated measurement, $Q$ approximates the improvement in signal significance~\cite{lhaaso-km2a,lhaaso-ml}.
Figure~\ref{fig:lhaaso} shows our original KM2A scans of accuracy, AUC, and the FPR at the score threshold maximizing $Q$.
This FPR should be read together with gamma efficiency because the threshold can vary.

Accuracy and AUC improve rapidly around $\mathcal{O}(10)$ training events and flatten by $10^{2}$--$10^{3}$ events, while the proton FPR continues to decrease toward $10^{6}$ events.
Thus, learning to classify most showers correctly does not exhaust the benefit of rejecting the rare proton showers that resemble gamma rays.
Even a small absolute reduction in their acceptance can matter when the initial background is large.
The scaling curves therefore identify the residual background tail as the relevant target for further training and validation, explaining why saturation of an average score need not mark the end of performance gains relevant to source discovery.

\subsection{Holistic Higgs event classification}

Holistic Higgs event classification uses all reconstructed particles in a collision to assign the event to a Higgs decay channel or a background process~\cite{holistic}.
The branching ratio for a given channel is the probability that a Higgs boson decays through that channel.

Collider experiments test the Standard Model both by producing new particles at high energies and by measuring the properties of known particles precisely enough to reveal departures from its predictions.
The Large Electron--Positron Collider (LEP) established stringent tests of electroweak interactions through precision studies of the $Z$ and $W$ bosons~\cite{lep-z,lep-w}.
The Large Hadron Collider (LHC) subsequently extended the accessible energy range, with ATLAS and CMS discovering the Higgs boson in 2012~\cite{atlas-higgs,cms-higgs}.
This discovery opened a direct route to studying the Higgs field's role in elementary-particle masses.
Measurements of Higgs production rates and branching ratios now test the predicted strengths of these interactions~\cite{higgs-rates}.

\begin{figure}[H]
\centering
\includegraphics[width=1\textwidth]{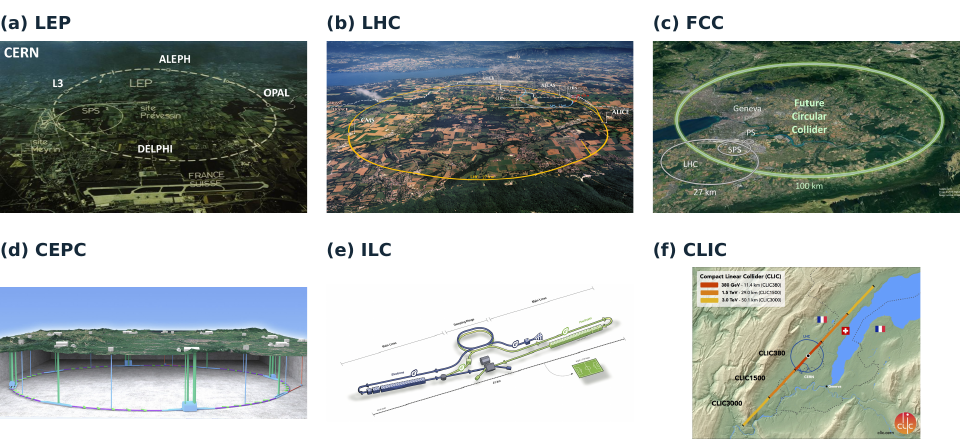}
\caption{Collider facilities and proposed designs. Panels (a)--(f) show LEP, LHC, the Future Circular Collider (FCC), CEPC, the International Linear Collider (ILC), and the Compact Linear Collider (CLIC). The ILC and FCC images show earlier 31-km and 100-km designs, and CLIC shows three energy stages. Image credits are as follows. LEP, J.~Qian's lecture. LHC, Maximilien Brice (CERN) via ESO. FCC, SGMK. CEPC, IHEP via \emph{Science}~\cite{cepc-science-image}. ILC, ILC Comms (CC BY-SA 3.0). CLIC, CERN (CC BY 4.0). Sources are collected in Ref.~\cite{collider-image-sources}.}
\label{fig:collider-facilities}
\par\vspace{1.5em}
\includegraphics[width=0.94\textwidth]{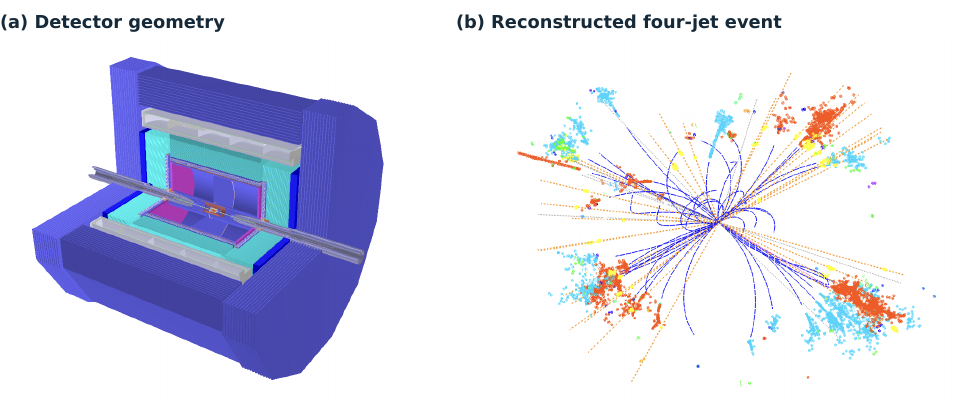}
\caption{Simulated CEPC-like detector geometry (left) and a reconstructed four-jet event (right), reproduced from Fig.~1 of Zhu et al.~\cite{acsi} (\href{https://arxiv.org/abs/2506.11783v4}{author version}, \href{https://creativecommons.org/licenses/by/4.0/}{CC BY 4.0}). The reconstructed particles provide the inputs for identifying the Higgs decay channel, inferring the origin of each jet, and assigning particles to parent bosons.}
\label{fig:cepc-display}
\end{figure}

Electron--positron Higgs factories would provide large Higgs samples under well-defined collision conditions.
The proposed Circular Electron Positron Collider (CEPC) and electron--positron Future Circular Collider (FCC-ee) use circular rings, while the International Linear Collider (ILC) and Compact Linear Collider (CLIC) use linear accelerators~\cite{higgs-factories}.
Figure~\ref{fig:collider-facilities} shows all six facilities.
The collider benchmarks below use simulated events with CEPC-like detector assumptions~\cite{cepc}, as illustrated in Figure~\ref{fig:cepc-display}.

Several Higgs decay modes produce similar hadronic final states, complicating the extraction of branching ratios from measured yields~\cite{holistic}.
We study $\mu^+\mu^-H$ and $\nu\bar\nu H$ events, where the associated $Z$ boson decays into muons and neutrinos, respectively.

An event-level ParticleNet classifier uses particle energies, momenta, and types together with track displacements from the collision point, which help identify heavy-hadron decays~\cite{holistic}.

\begin{figure}[H]
\centering
\includegraphics[width=0.99\textwidth]{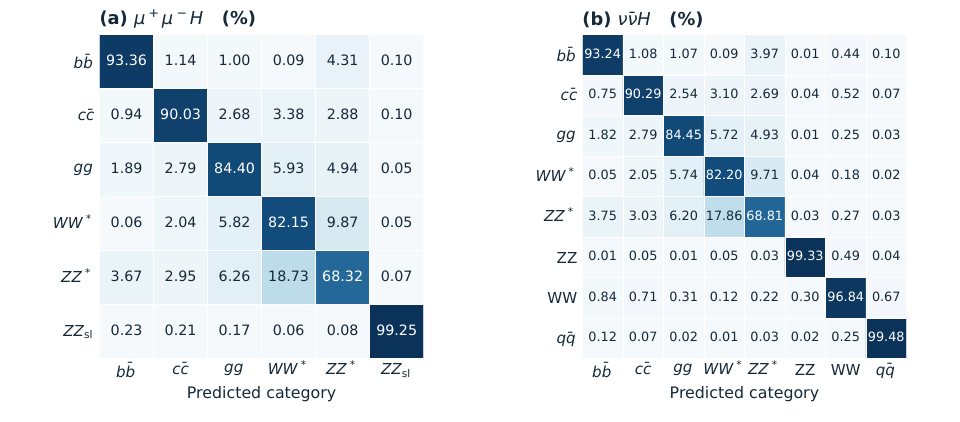}
\caption{Higgs classification in (a) $\mu^+\mu^-H$ and (b) $\nu\bar\nu H$, redrawn from Fig.~2 of Ref.~\cite{holistic}. Each row gives the percentage of events from one process assigned to each predicted category. $ZZ_{\rm sl}$ denotes semileptonic $ZZ$ decays.}
\label{fig:higgs-confusion}
\par\medskip

\includegraphics[width=\textwidth]{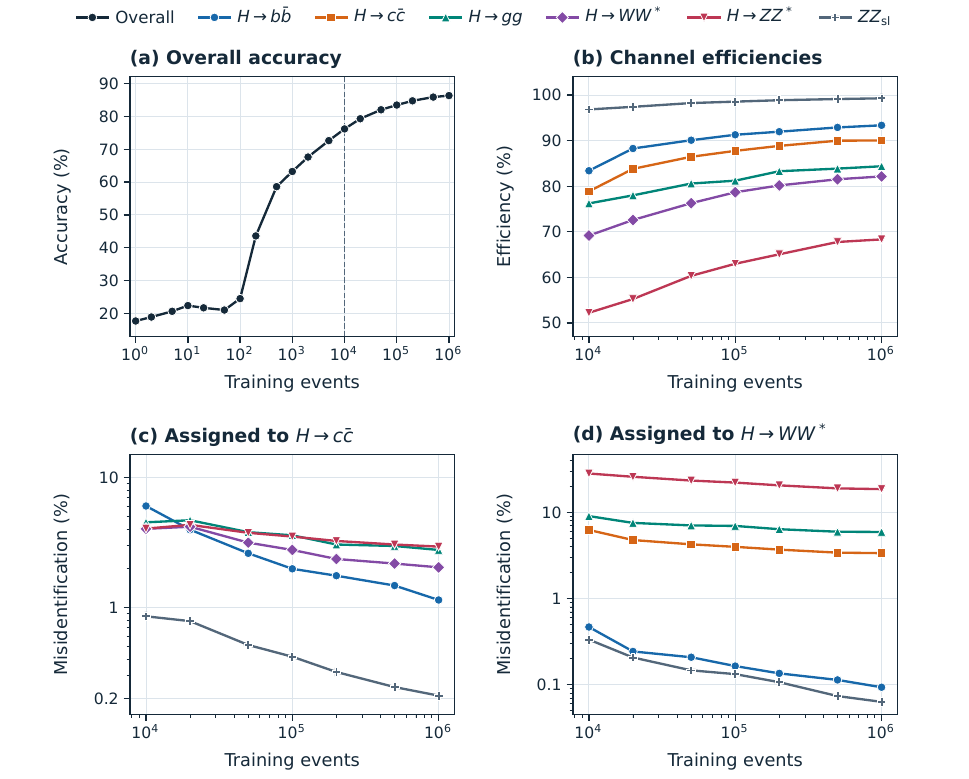}
\caption{Holistic classification of $\mu^+\mu^-H$ events, redrawn from Fig.~6 of Ref.~\cite{holistic}. The upper panels show overall accuracy and channel efficiencies. The vertical line marks the first sample size with channel-level results. The lower panels show migrations into $H\to c\bar c$ and $H\to WW^*$.}
\label{fig:holistic}
\end{figure}

\Needspace{5\baselineskip}
Total accuracy is the fraction of correctly classified events.
Each row of the confusion matrix in Figure~\ref{fig:higgs-confusion} gives the distribution of predicted categories for one true process.
A diagonal entry gives the channel efficiency. Each off-diagonal entry gives the fraction of events that migrate to another category.

\Needspace{6\baselineskip}
The diagonal efficiencies are about $93\%$ for $H\to b\bar b$, $90\%$ for $H\to c\bar c$, and $84\%$ for $H\to gg$, but only $68$--$69\%$ for $H\to ZZ^*$.
In both analyses, approximately $18$--$19\%$ of true $H\to ZZ^*$ events are assigned to $H\to WW^*$, compared with about $10\%$ in the reverse direction.
This overlap motivates following individual channel migrations as the training sample grows.

The total accuracy in Figure~\ref{fig:holistic} begins a pronounced rise around $10^{2}$ training events and improves more gradually toward $10^{5}$--$10^{6}$ events.
Beneath this common trend, the efficiencies for $H\to WW^*$ and $H\to ZZ^*$ continue to gain substantially, while the $H\to b\bar b$ contribution misidentified as $H\to c\bar c$ is strongly reduced.
Confusion of $H\to ZZ^*$ with $H\to WW^*$ remains comparatively large, consistent with both decays producing four-quark final states.
Scaling thus identifies which channel separations still benefit from more data and which deserve focused reconstruction or modeling studies.
A gain in total accuracy can consequently differ from the progress relevant to a particular branching-ratio measurement.

\subsection{Jet origin identification}

Jet origin identification (JOI) infers the quark or gluon that initiated a jet from its observed constituents.
The 11 possible origins are five quark flavors $(b,c,s,u,d)$, their antiquarks, and the gluon~\cite{joi}.
The flavor helps distinguish Higgs decay modes. Separating quarks from antiquarks of the same flavor also provides charge information for tests of electroweak interactions~\cite{lep-z}.

In simulated Higgs-factory events, we evaluate these two decisions separately for charm jets.
The flavor-tagging efficiency is the fraction of all true charm jets labeled $c$ or $\bar c$.
Among these correctly flavor-tagged jets, the charge-flip rate is the fraction for which the classifier interchanges $c$ and $\bar c$~\cite{bbt}.
The two denominators distinguish a failure to recognize charm from an error in assigning its charge.

\begin{figure}[!htbp]
\centering
\includegraphics[width=0.6\textwidth]{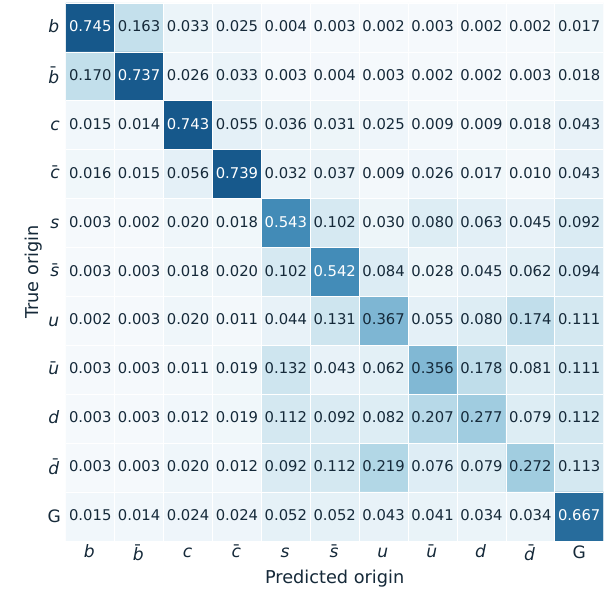}
\caption{Eleven-class jet-origin confusion matrix for the reference ParticleNet study of simulated $\nu\bar\nu H$, $H\to jj$ events at $\sqrt{s}=240$~GeV~\cite{joi}, assuming perfect identification of leptons and charged-hadron species. Each jet is assigned to the class with the highest score. Rows are true origins and columns predicted origins, with entries given as fractions normalized to unity per row. The label $G$ denotes gluons.}
\label{fig:joi-confusion}
\end{figure}
Figure~\ref{fig:joi-confusion} illustrates the distinction between flavor and charge for ParticleNet.
Rows denote true origins and columns predicted origins, with each row normalized to unity.
For true $b$ jets, $74.5\%$ are labeled $b$ and $16.3\%$ are labeled $\bar b$, retaining the flavor despite the incorrect charge assignment.
For true $c$ jets, the corresponding fractions are $74.3\%$ and $5.5\%$.
The heavy-flavor classes also have more prominent diagonal entries than the light-quark classes.
The $c\to\bar c$ entry is normalized to all true $c$ jets, so it is not itself the conditional charge-flip rate plotted in the scaling study.

\Needspace{6\baselineskip}
We compare how three models learn flavor and charge as the training sample grows.
ParticleNet combines local groups of particles. The Particle Transformer (ParT)~\cite{part} uses \emph{attention} to weight the contribution of one particle to the representation of another according to their pair properties.
BigBang-Neutron (BBT-Neutron)~\cite{bbt} is a Transformer that encodes numerical particle measurements as a sequence.

\begin{figure}[H]
\centering
\includegraphics[width=\textwidth]{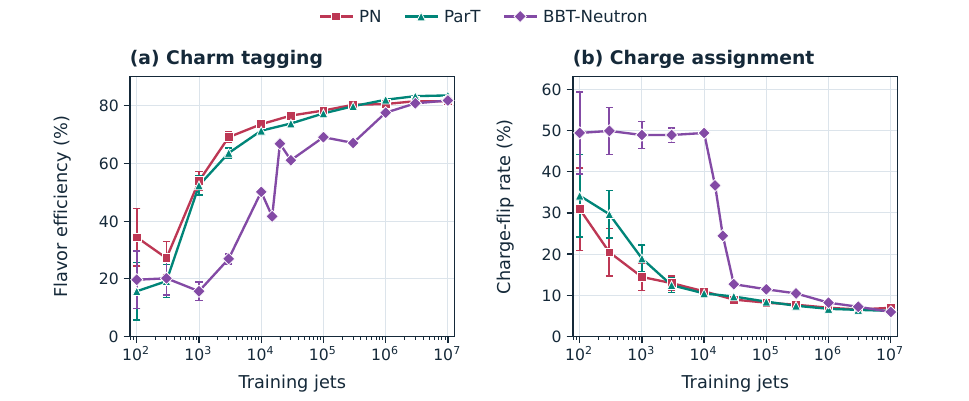}
\caption{Charm-jet flavor-tagging efficiency (left) and charge-flip rate (right) versus training sample size for ParticleNet (PN), ParT, and BBT-Neutron, redrawn from Figs.~4(b) and 5(b) of Wu et al.~\cite{bbt}. Error bars are shown through 3,000 jets. At larger sample sizes the markers obscure their endpoints in the source figures.}
\label{fig:joi}
\end{figure}

Figure~\ref{fig:joi} shows that ParticleNet and ParT improve strongly over roughly $10^{2}$--$10^{3}$ training jets.
BBT-Neutron recovers flavor before the charge-flip rate departs substantially from the random value of one half.
The charge-flip rate falls from about $49\%$ at $10^4$ training jets to $24\%$ at $2\times10^4$ and $13\%$ at $3\times10^4$.
At $10^{6}$--$10^{7}$ jets, the architectures reach broadly comparable performance, with metric-dependent differences.
Scaling therefore separates attainable performance from the data needed to reach it and shows that flavor and charge need not become learnable at the same sample size.
Sample efficiency describes how few training examples a model needs to reach a specified performance level. The earlier gains of ParticleNet and ParT suggest an advantage when labeled jets are scarce, although the input representations also differ.

\section{Grouping}

Identifying particles or event categories does not by itself reconstruct a decay.
A measurement also needs to know which observed particles share a parent.
The following tasks recover this structure by partitioning a complete event or by combining selected decay products.

\subsection{Color-singlet identification}

A color singlet is a system with zero net color charge. In fully hadronic $ZH$, $ZZ$, and $WW$ events at an electron--positron Higgs factory, each boson produces one such system.
Color-singlet identification (CSI) assigns each reconstructed particle to one of the two parent bosons~\cite{acsi}.
Figure~\ref{fig:cepc-display} illustrates the assignment problem in a four-jet event.
Assigning a particle to the wrong parent transfers energy between the two reconstructed systems. This can broaden their mass peaks even when the individual particles are well measured.

The misclassified energy ratio is the fraction of the total reconstructed event energy carried by particles assigned to the wrong parent.
Weighting mistakes by energy connects the assignment error to the boson momenta and masses.
Conventional methods first cluster particles into jets and then match jets to boson candidates~\cite{lep-w,acsi}, whereas this benchmark seeks a direct particle-level assignment.
The aim is to preserve the energy belonging to each boson so that its momentum and mass can be reconstructed correctly.

\begin{figure}[H]
\centering
\includegraphics[width=\textwidth]{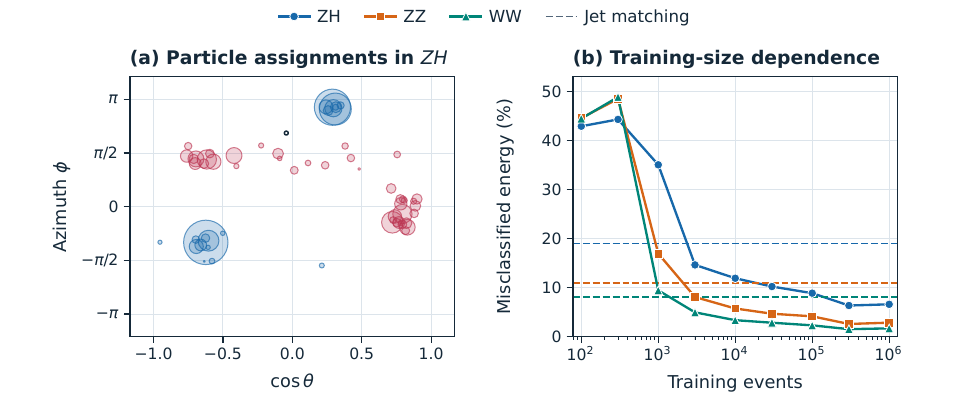}
\caption{Color-singlet identification, redrawn from Fig.~3 of Zhu et al.~\cite{acsi} (\href{https://creativecommons.org/licenses/by/4.0/}{CC BY 4.0}). (a) In a fully hadronic $ZH$ event at $240$~GeV, color indicates the inferred parent and marker area scales with particle energy. Open circles denote incorrect assignments. (b) Misclassified energy fraction versus training sample size for $ZH$, $ZZ$, and $WW$. Dashed lines give the corresponding jet-clustering and matching baselines.}
\label{fig:csi}
\end{figure}

We use a Particle Transformer model within the Advanced Color-Singlet Identification (ACSI) approach to assign each reconstructed particle to a parent boson.
Its attention mechanism lets each assignment draw on information from other particles across the event, so the grouping can use the collective pattern of a decay.
Figure~\ref{fig:csi} compares the learned assignments with conventional jet-clustering-and-matching baselines for $ZH$, $ZZ$, and $WW$ events.

The misclassified energy ratio decreases rapidly around $10^{3}$ training events and falls below the conventional baselines at a few times $10^{3}$ events.
Further improvement becomes gradual, with the curves approaching plateaus near $3\times10^{5}$ events at topology-dependent residual levels.
The crossing of the conventional baseline marks the sample size at which the learned assignments begin to preserve more of the energy of each boson.
The remaining differences between topologies identify where studies of particle overlap and reconstruction information may be most useful.
They reveal persistent difficulties in the physical association task, although the plateau alone cannot determine their cause.

\subsection{From leaves to the tree: neutral-pion reconstruction}

Neutral-pion reconstruction here means identifying photon pairs from the same $\pi^0\to\gamma\gamma$ decay.
This is a first step in the From-Leaves-To-the-Tree (FLTT) strategy, which builds a decay tree by combining reconstructed final particles (the leaves) into intermediate candidates.
Each combination helps recover the momentum and decay geometry of a parent particle, providing information about its identity and spin.

\begin{figure}[H]
\centering
\includegraphics[width=0.99\textwidth]{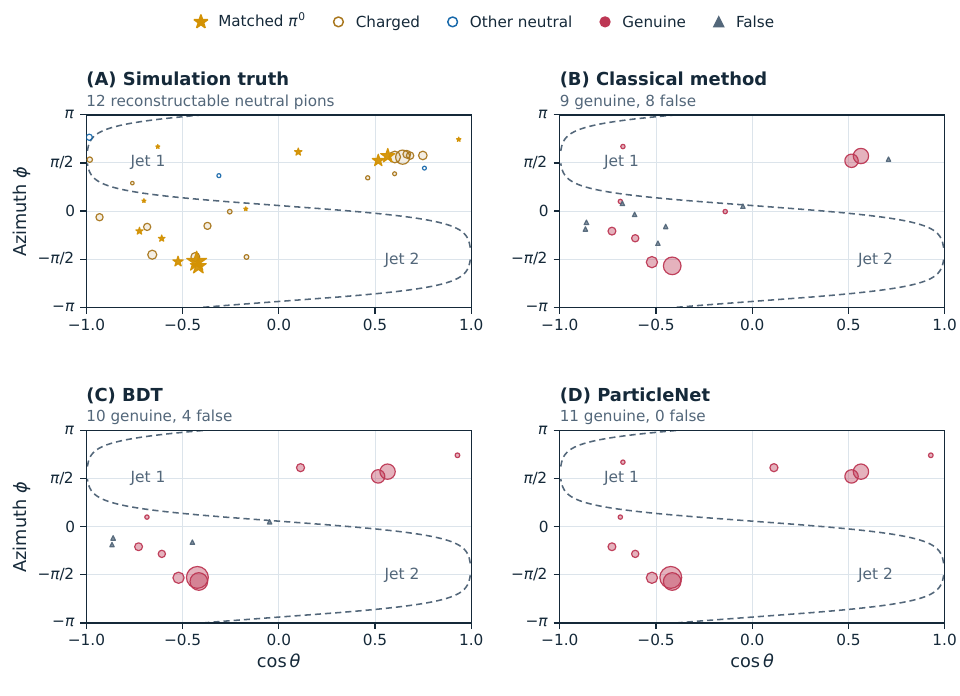}
\caption{Neutral-pion reconstruction in one simulated $Z\to q\bar q$ event, redrawn from Fig.~9 of Ref.~\cite{pi0}. Dashed lines separate the two jets. (A) All 12 generated $\pi^0$ mesons are reconstructable (gold stars). The event also contains 16 charged particles, three other neutral particles and no photons from other sources. (B) The classical method uses the nominal mass window (MW) to select 9 genuine and 8 false candidates. With a sixfold wider window for preselection, (C) the boosted decision tree (BDT) selects 10 genuine and 4 false candidates, and (D) ParticleNet selects 11 genuine and no false candidates. Red circles mark genuine candidates and gray triangles mark false candidates.}
\label{fig:pi0-display}
\end{figure}

Neutral pions are common in hadronic decays.
For example, recovering the $\pi^0$ in $\tau^\pm\to\rho^\pm\nu_\tau$, $\rho^\pm\to\pi^\pm\pi^0$ supports tau-polarization and Higgs spin-correlation studies~\cite{lep-z,bower}.
A mass window (MW) selects pairs whose invariant mass lies within a specified interval around the $\pi^0$ mass.
Two photons from different parents can also fall within this window (Figure~\ref{fig:pi0-display}).
Missing a neutral pion reduces the usable sample, while a false pairing can distort the reconstructed parent decay.
To examine this ambiguity across event environments, we study $Z\to\tau^+\tau^-$ and $Z\to q\bar q$ at the $Z$ pole, together with $\nu\bar\nu H$ and $q\bar q H$ at $240$~GeV, using a CEPC-like fast simulation.
Higgs decays are inclusive. The $q\bar q H$ sample is $ZH$ with a hadronic $Z$ decay. The $\nu\bar\nu H$ sample includes Higgsstrahlung, $WW$ fusion, and their interference~\cite{pi0}.

We count a $\pi^0$ decay as reconstructable if both daughter photons are reconstructed and matched to that decay in the simulation.
A pair is genuine if its two photons come from the same $\pi^0$. All other pairs are false candidates.

For the four neutral-pion curves included in the exponential fits, we use the boosted decision tree (BDT) of Ref.~\cite{pi0} in every process.
After a loose mass-window preselection, the BDT, implemented with XGBoost~\cite{xgboost}, evaluates 21 photon-pair observables.
The single-event example in Figure~\ref{fig:pi0-display} also illustrates ParticleNet, which uses the same pair features together with the surrounding photons.

\clearpage
The efficiency $\epsilon$ is the fraction of reconstructable $\pi^0$ decays recovered by a selected pair.
The purity $P$ is the fraction of selected pairs that are genuine.
We use their product $\mathcal M=\epsilon P$ to evaluate candidate selection~\cite{pi0}.

In Figure~\ref{fig:pi0-display}(D), all 11 pairs selected by ParticleNet are genuine, so $P=1$.
They account for 11 of the 12 reconstructable decays, giving $\epsilon=11/12$.

The selection permits a photon to appear in more than one candidate pair.
The baseline selects pairs by invariant mass alone. The mass-window width and the BDT threshold are chosen to maximize $\mathcal M$ on validation data~\cite{pi0}. The reported learning curves use that validation sample.

\clearpage
\begin{figure}[H]
\centering
\includegraphics[width=\textwidth]{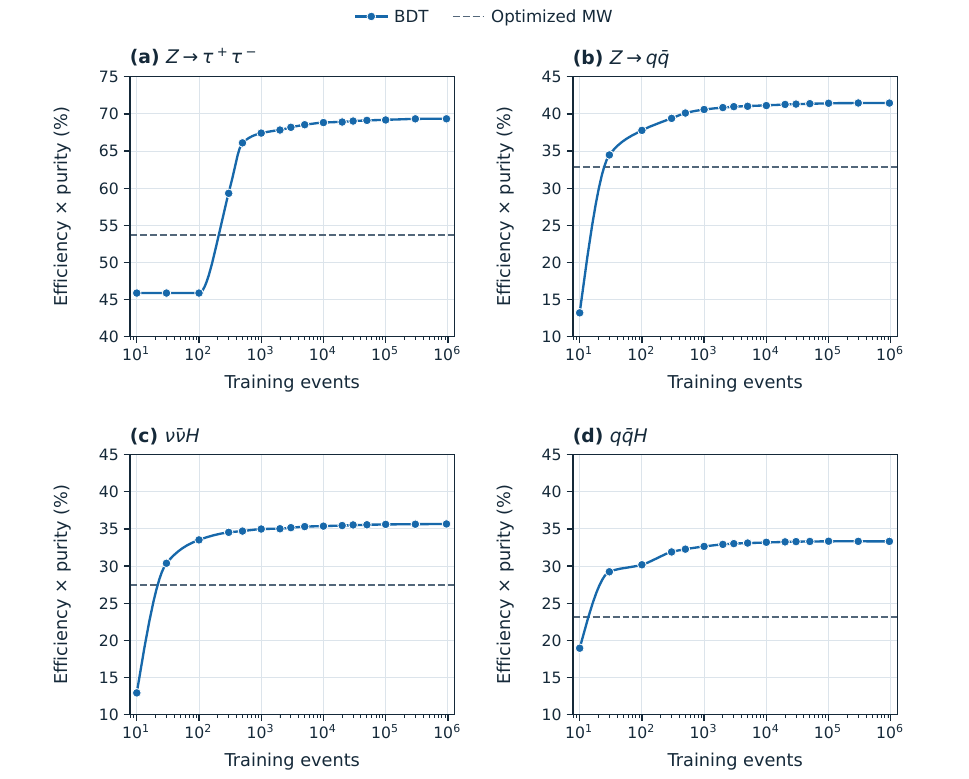}
\caption{Neutral-pion efficiency times purity on the validation sample. The BDT learning curves are redrawn from Fig.~7 of Wang et al.~\cite{pi0} for (a) $Z\to\tau^+\tau^-$, (b) $Z\to q\bar q$, (c) $\nu\bar\nu H$, and (d) $q\bar q H$. The electromagnetic calorimeter has stochastic and constant resolution terms of 3\% and 1\%, respectively. Dashed lines mark the optimized mass-window baselines. In panels (a)--(d), the preselection half-width is 5, 6, 6, and 10 times the optimized half-width, respectively. Lines connecting the data points interpolate in $\log_{10}N$ to guide the eye.}
\label{fig:fltt-scaling}
\end{figure}

Figure~\ref{fig:fltt-scaling} shows how the training sample size needed for the BDT to outperform the optimized mass window varies across the four processes.
For $Z\to\tau^+\tau^-$ (panel~(a)), $\mathcal M$ remains near $45.9\%$ through 100 training events, below the baseline of $53.7\%$. At 300 events, the first sampled point above the baseline, it reaches $59.3\%$.
In the other three processes (panels~(b)--(d)), the BDT already exceeds the corresponding baseline at 30 events.

The largest gain over the mass window occurs in $Z\to\tau^+\tau^-$, where the BDT takes the most training events to surpass the baseline.
At $9.5\times10^5$ events, $\mathcal M$ reaches $69.3\%$ in this channel, a gain of 15.7 percentage points.
The corresponding gains for $Z\to q\bar q$, $\nu\bar\nu H$, and $q\bar q H$ are 8.6, 8.2, and 10.2 percentage points, respectively.

Most of the improvement occurs within the first $10^3$ training events. Increasing the sample from $10^3$ to $9.5\times10^5$ events raises $\mathcal M$ by 1.9 percentage points for $Z\to\tau^+\tau^-$ and by less than one percentage point in each of the other processes.

\section{Regression}

\subsection{Hadron energy measurement}

In hadron energy regression, a model estimates the incident energy of a hadron from the energy deposits, or hits, it produces in a calorimeter.
The reference estimate is the sum of these deposits with a global recalibration.
Hadrons carry much of the energy in many collision events, so their energy estimates affect both reconstructed masses and the inferred energy carried by undetected particles.
For hadrons, nuclear breakup, undetected energy, and fluctuations in the electromagnetic and hadronic components mean that the same visible energy sum can correspond to different incident energies~\cite{calice-compensation}.
High-granularity calorimeters record the shower as many individual hits, retaining spatial and timing information that may help account for these fluctuations~\cite{hreg}.

\begin{figure}[!htbp]
\centering
\includegraphics[width=0.97\textwidth]{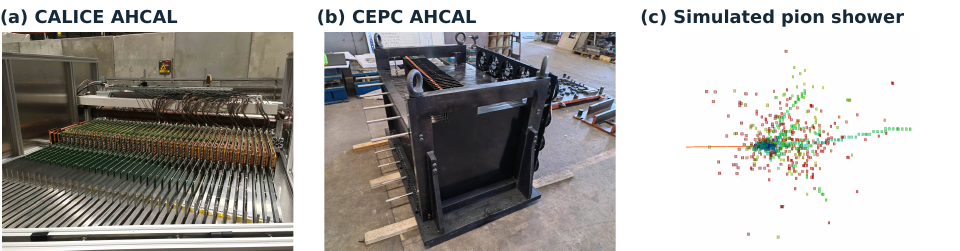}
\caption{High-granularity calorimeters and a simulated hadron shower. (a) Absorber stack and readout boards of the CALICE AHCAL prototype~\cite{calice-ahcal}. (b) Assembled CEPC AHCAL prototype~\cite{cepc-ahcal}. (c) Simulated 30-GeV charged pion entering from the left, adapted from Fig.~2 of Ref.~\cite{hreg}. Each marker denotes a hit, with color encoding the hit-time residual. The simulated calorimeter geometry differs from those of the two prototypes.}
\label{fig:regression-display}
\end{figure}

Figure~\ref{fig:regression-display}(a,b) shows the CALICE and CEPC analog hadron calorimeter (AHCAL) prototypes~\cite{calice-ahcal,cepc-ahcal}.
Both combine steel absorber plates with layers of small, individually read out scintillator tiles to resolve the internal structure of showers.

To study these fluctuations at the level of a single hadron, the benchmark uses simulated charged-pion showers in a CEPC-based detector model with a silicon--tungsten electromagnetic calorimeter and a glass--steel hadronic calorimeter~\cite{hreg}.
Figure~\ref{fig:regression-display}(c) illustrates the resulting shower information.
We test whether the shower structure improves the estimate beyond the recalibrated sum.

\begin{figure}[H]
\centering
\includegraphics[width=\textwidth]{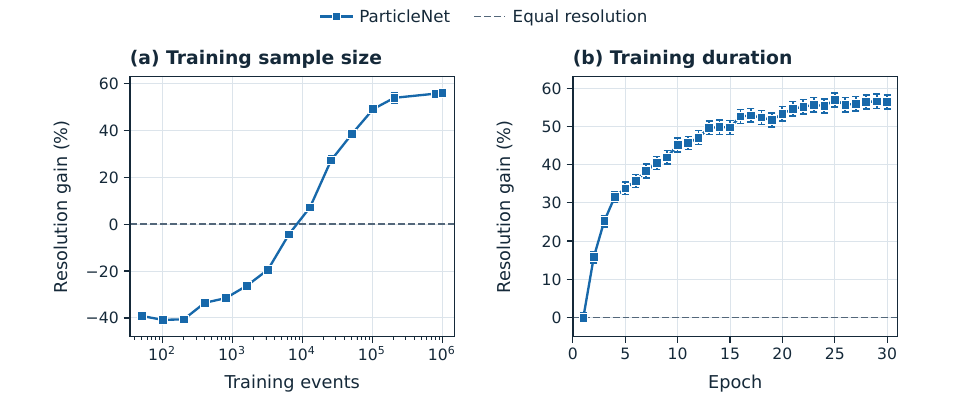}
\caption{Charged-pion resolution gain versus training sample size (left) and epoch (right) at $30$~GeV/$c$, redrawn from Fig.~6 of Yang et al.~\cite{hreg}. The dashed lines mark equal resolution for ParticleNet and the energy sum. Error bars indicate central 68\% bootstrap intervals from the test sample.}
\label{fig:regression}
\end{figure}

ParticleNet predicts the incident energy from the positions, deposited energies, and times of the calorimeter hits.
At a fixed test momentum of $30$~GeV/$c$, we quantify the spread of the reconstructed energies using the resolution $R=\mathrm{RMS}_{90}/\mathrm{Mean}_{90}$.
The numerator and denominator are the root-mean-square spread and mean in a narrow interval containing approximately 90\% of the reconstructed energies~\cite[Appendix~B]{hreg}.
Let $R_{\mathrm{sum}}$ and $R_{\mathrm{ML}}$ denote the resolutions of the matched, recalibrated sum and ParticleNet, respectively.
Following Eq.~(3.8) of Ref.~\cite{hreg}, we define the resolution gain in Figure~\ref{fig:regression} as
\begin{equation}
 I=100\%\left(\frac{R_{\mathrm{sum}}}{R_{\mathrm{ML}}}-1\right).
 \label{eq:resolution-gain}
\end{equation}
In Eq.~\ref{eq:resolution-gain}, a positive gain means that ParticleNet gives a narrower relative spread. Response bias and tails require separate checks.

The gain changes sign between 6,400 and 12,800 training events, rising from about $-4\%$ to $+7\%$.
It reaches $54\%$ near $2\times10^5$ events and about $56\%$ at both $8\times10^5$ and $10^6$ events.
In the epoch scan, the gain reaches $45\%$ by epoch 10 and varies little over epochs 20--30.

The crossing of the baseline indicates how many events are needed to improve on the sum. The plateau in the epoch scan suggests little benefit from longer training under these conditions.

\section{A common exponential description of learning curves}

\begingroup
\color{fitink}

We measure the training sample size $x=N$ in events for 28 curves (Figures~\ref{fig:lhaaso}, \ref{fig:holistic}, \ref{fig:csi}(b), \ref{fig:fltt-scaling}, and~\ref{fig:regression}(a)) and in jets for six curves (Figure~\ref{fig:joi}).
In Figure~\ref{fig:regression}(b), $x=T$ counts training epochs.
Let $\Delta=|y-y_\infty|$ be the gap between the observable $y$ and its asymptote $y_\infty$. If equal increments in $x$ reduce $\Delta$ by a fixed fraction, the gap decays exponentially at a rate $k>0$.
The exponential form~\cite{viering,lcdb} with fitted value $y_r$ at the smallest sampled count $x_r$ is
\begin{equation}
 y(x)=y_\infty+(y_r-y_\infty)e^{-k(x-x_r)},\qquad x\geq x_r .
 \label{eq:exponential-slice}
\end{equation}
The gap falls to $1/e$ of its initial value over the characteristic interval $\tau=1/k$ and halves over $\tau\ln 2$.
For the two scans in Figure~\ref{fig:regression}, the fitted values of $\tau\ln 2$ are about $1.3\times10^4$ training events and 3.8 epochs, respectively.

We fit $y_r$, $y_\infty$, and $k$ separately for each curve by equal-weight least squares in the original observable, respecting its bounds and direction of change.
The precision of the points digitized from our KM2A plots and the collider studies~\cite{holistic,bbt,acsi,pi0,hreg} limits that of the fitted parameters (Table~\ref{tab:scaling-summary}).
We normalize the root-mean-square residual by the observed range to obtain the normalized root-mean-square error (NRMSE).
Across the 35 fits, the median coefficient of determination $R^2$ is 0.967 and the median NRMSE is $6.5\%$. Appendix~\ref{app:exponential-fits} gives the individual fits and Table~\ref{tab:fit-quality} summarizes their quality by benchmark.

\begin{table}[!htbp]
\centering
\begin{minipage}{\textwidth}
\centering
\color{fitink}
\captionsetup{font={small,color=fitink}}
\caption{Exponential fits to the 35 learning curves. Parentheses give the number of distinct curves in each row. Ranges span channels, topologies, or models and describe variation across fits. The fitted asymptote $y_\infty$ is in percent. The units of $\tau$ are events, jets (JOI), or epochs (last row), and $k$ is in the corresponding inverse units.}
\label{tab:scaling-summary}
\footnotesize
\setlength{\tabcolsep}{3pt}
\renewcommand{\arraystretch}{1.12}
\begin{tabular}{@{}>{\raggedright\arraybackslash}p{0.17\textwidth}
                >{\raggedright\arraybackslash}p{0.27\textwidth}
                >{\centering\arraybackslash}p{0.13\textwidth}
                >{\centering\arraybackslash}p{0.19\textwidth}
                >{\centering\arraybackslash}p{0.17\textwidth}@{}}
\toprule
Task & Observable / model (curves) & $y_\infty$ [\%] & $k$ & $\tau=1/k$ \\
\midrule
LHAASO & Accuracy (1) & 97.1 & $7.0\times10^{-2}$ & $14$ \\
& AUC (1) & 99.6 & $9.9\times10^{-2}$ & $10$ \\
& Proton FPR$^{\dagger}$ (1) & $0^{\dagger}$ & $1.0\times10^{-1}$ & $9.8$ \\
\addlinespace
Holistic Higgs & Total accuracy (1) & 80.1 & $1.6\times10^{-3}$ & $6.2\times10^{2}$ \\
& Channel efficiency (6) & 67.5--99.1 & $(1.4$--$4.9)\times10^{-5}$ & $(2.0$--$7.2)\times10^{4}$ \\
& Misidentification (10) & 0.096--19.2 & $8.7\times10^{-6}$--$1.0\times10^{-4}$ & $9.5\times10^{3}$--$1.2\times10^{5}$ \\
\addlinespace
Jet origin & Flavor efficiency (3) & 75.1--78.9 & $(0.60$--$7.3)\times10^{-4}$ & $(1.4$--$17)\times10^{3}$ \\
& Charge-flip rate (3) & 8.0--8.7 & $3.9\times10^{-5}$--$1.8\times10^{-3}$ & $5.4\times10^{2}$--$2.5\times10^{4}$ \\
\addlinespace
Color singlet & Misclassified energy (3) & 2.3--8.5 & $(0.49$--$1.4)\times10^{-3}$ & $(0.71$--$2.1)\times10^{3}$ \\
\addlinespace
$\pi^0$ pairing & Eff.\,$\times$\,purity / BDT (4) & 32.8--68.9 & $(0.32$--$7.6)\times10^{-2}$ & $13$--$314$ \\
\addlinespace
Hadron energy & Resolution gain / statistics (1) & 52.2 & $5.4\times10^{-5}$ & $1.9\times10^{4}$ \\
& Resolution gain / epochs (1) & 55.6 & $1.8\times10^{-1}$ & $5.4$ \\
\bottomrule
\end{tabular}
\par\smallskip
\raggedright
$^{\dagger}$The proton FPR fit reaches the lower bound of zero. Its scale reflects the early decline and is unreliable for the subsequent evolution of rare errors.
\end{minipage}
\end{table}

The gap obeys $d\Delta/dx=-k\Delta$, the same equation that describes exponential attenuation. A narrow monoenergetic photon beam of initial intensity $I_0$ traversing a homogeneous medium of thickness $\ell$ and attenuation coefficient $\mu$ has transmitted intensity $I_0e^{-\mu\ell}$. The fraction removed is $1-e^{-\mu\ell}$~\cite{nist-attenuation}.
This analogy illustrates how the remaining gap can shrink as the model learns. The shared functional form alone establishes neither a common microscopic mechanism nor a measure of the information learned.

\paragraph{What the parameters tell us.}
At fixed units of $x$, a larger $k$ indicates a faster approach to a curve's own plateau. On a logarithmic horizontal axis, the magnitude of the fitted slope is
\begin{equation}
 \left|\frac{\mathrm{d}y}{\mathrm{d}\ln x}\right|
 = kx\,|y_r-y_\infty|\,e^{-k(x-x_r)} .
 \label{eq:log-slope}
\end{equation}
For a nonconstant fit, the slope magnitude peaks at $x=\tau$ if the scan covers that value. This scale locates the steepest part of the transition from rapid improvement to saturation.

For $\pi^0$ reconstruction with the BDT (Figure~\ref{fig:fltt-scaling}), $Z\to\tau^+\tau^-$ gives $k\simeq3.2\times10^{-3}$ per event ($\tau\simeq314$ events).
For $Z\to q\bar q$, $\nu\bar\nu H$, and $q\bar q H$, the fitted scales cluster between 13 and 15 events despite plateaus ranging from $32.8\%$ to $40.7\%$ (Figure~\ref{fig:fits-atlas-2}, panels 10--12).
All three scales lie between the first two sampled points at 10 and 30 events, so their ordering is poorly constrained.
Within CSI, $ZH$ has a longer fitted scale than $WW$ ($2.1\times10^3$ versus $7.1\times10^2$ events) and a higher fitted residual fraction of misassigned energy ($8.5\%$ versus $2.3\%$).

The fitted rate depends on the counting unit, sampled interval, metric, inputs, and training protocol. Rates per event and per epoch are not directly comparable.
The fitted plateau need not represent a physical limit. For the LHAASO proton FPR, the fit tracks the initial decline but underestimates the residual background at large sample sizes (Figure~\ref{fig:fits-atlas-1}, panels 03--04).

\paragraph{Two-stage S curves in neutral-pion reconstruction.}
Although the exponential saturation model describes many of the learning curves, some exhibit a multistage sigmoidal pattern. An apparent plateau may be followed by a renewed period of rapid improvement.
The BDT curves in Figure~\ref{fig:fltt-scaling} show a single rapid rise. Figure~\ref{fig:pi0-stages}, however, shows two distinct rises for the MLP and PN in panel~(a) and for PN and ParT in panels~(b)--(d). A single exponential cannot capture both stages because Eq.~\ref{eq:log-slope} permits only one peak in the magnitude of the slope with respect to $\ln N$.
In $Z\to\tau^+\tau^-$ events (panel~(a)), ParT shows one dominant rise.
Starting at 300 training events, three successive tenfold increases in $N$ raise the PN score by 20.5, 2.2, and 10.0 percentage points, respectively.
For the MLP, the corresponding gains starting at 30 events are 5.5, 1.0, and 14.2 points.
In panels (b)--(d), ParT gains 8.9--11.4 points from $10^3$ to $10^4$ events and 13.6--16.0 points from $10^4$ to $10^5$ events. Over the latter interval, the MLP gains less than one percentage point in each process. The second rise is more gradual for PN than for ParT. An apparent plateau can therefore underestimate the benefit of further training.
For PN in $Z\to\tau^+\tau^-$ and ParT in $\nu\bar\nu H$, Wang et al.~\cite{pi0} attribute the later gain mainly to improved purity.
One possibility is that the networks first reject obvious mismatches and need more examples to distinguish genuine pairs from false combinations with similar kinematics.
PN and ParT encode the surrounding photons explicitly, whereas the MLP uses only pair observables~\cite{pi0}. 
The second rise of the MLP curve in panel~(a) suggests that an explicit representation of the surrounding photons is not essential for this behavior.

\begin{figure}[H]
\centering
\includegraphics[width=\textwidth]{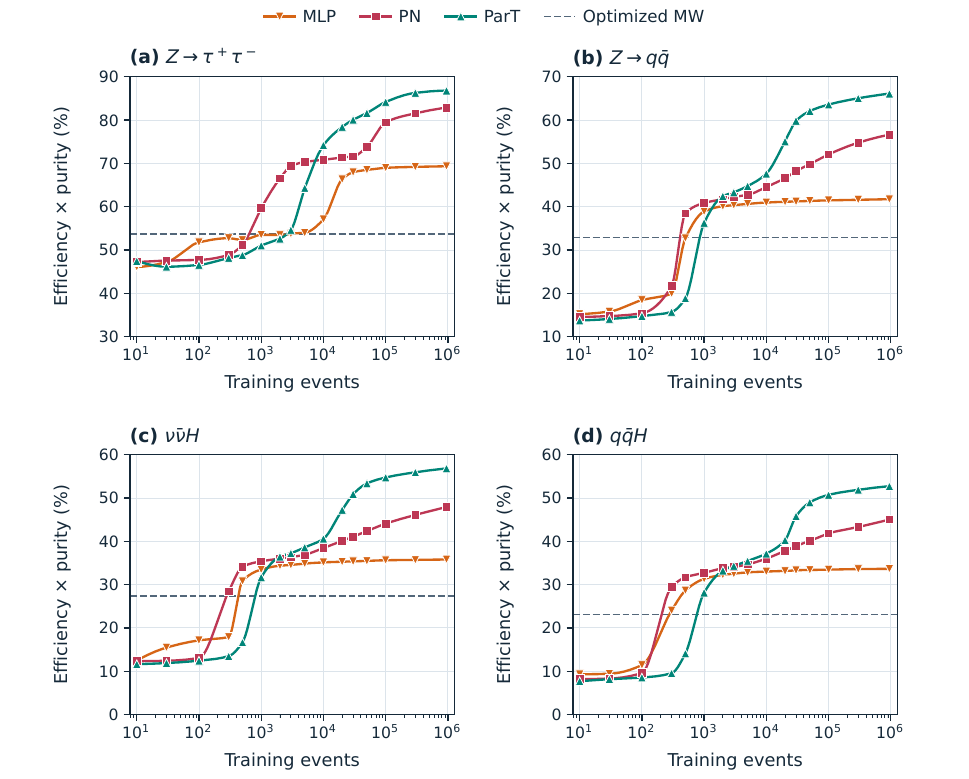}
\caption{Validation efficiency times purity $\mathcal M=\epsilon P$ for the multilayer perceptron (MLP), ParticleNet (PN), and Particle Transformer (ParT) in the four processes of Figure~\ref{fig:fltt-scaling}. Data are from Fig.~7 of Wang et al.~\cite{pi0}. Dashed lines mark the optimized mass-window baselines. Interpolation in $\log_{10}N$ guides the eye.}
\label{fig:pi0-stages}
\end{figure}

\endgroup

\section{Conclusions}

We studied how model performance scales with training sample size across six benchmarks in astrophysics and particle physics spanning classification, grouping, and regression.
Despite differences in the underlying physics, experimental data, model architectures, and evaluation metrics, the learning curves often exhibited a similar S-shaped pattern when plotted against the logarithm of the training sample size.
The onset of rapid improvement and the approach to saturation mark two regions of particular diagnostic interest.
Substantial gains often emerged with tens to a few thousand training examples, whereas some curves began to flatten only at $10^5$--$10^6$ examples.
The locations of these two regions varied with the task, metric, and architecture.
One interpretation of the recurring S shape is that each independently sampled event gives the model another opportunity to learn task-relevant correlations from the detector signals.
As the model learns these correlations, further events can strengthen the statistical evidence for them while yielding progressively smaller gains in performance.

\fitrevision{We fitted a single exponential independently to each of the 35 learning curves. The median $R^2$ was 0.967 and the median normalized root-mean-square error was $6.5\%$.
For the sample-size curves that follow this form, the average gain per additional training example is proportional to the remaining gap to the fitted asymptote $y_\infty$.
The fitted rate $k$ sets the characteristic sample size $\tau=1/k$ over which this gap falls to $1/e$ of its previous value.
For $\pi^0$ reconstruction with the BDT, the characteristic sample size was about $3.1\times10^2$ events for $Z\to\tau^+\tau^-$ and only 13--15 events for the other three processes.
The fitted parameters are empirical and must be interpreted in the context of the data and training protocol.}

Differences between learning curves illustrate the diagnostic value of AI scaling for scientific data analysis.
In gamma--hadron identification at LHAASO, accuracy and AUC leveled off by $10^2$--$10^3$ training events, while the proton false-positive rate at the threshold maximizing $Q$ continued to decline as the sample grew to $10^6$ events.
In jet origin identification, the sample sizes required to learn jet flavor and to distinguish quarks from antiquarks differed across architectures.
In neutral-pion reconstruction, the BDT surpassed the mass-window baseline later in $Z\to\tau^+\tau^-$ than in the other three processes, yet achieved its largest gain over that baseline in this channel.
Together with the separate scans of training sample size and training duration in hadron energy regression, these results show how comparisons across observables, event topologies, inputs, and architectures can help identify factors that may limit performance.
Such comparisons can guide decisions about whether to expand the training sample, train for longer, modify the architecture, or incorporate additional physical information.

More broadly, AI scaling provides a systematic way to study how the scientific question, the experimental data, and the model jointly determine performance.
The question defines what information must be recovered, the measurements determine what information is available, and the architecture and training procedure influence how effectively the model uses it.
Physically meaningful observables and controlled experimental conditions allow us to investigate how models learn correlations in complex data.
In turn, comparing learning curves across conditions can reveal information that models have yet to exploit and highlight physical ambiguities that remain difficult to resolve.
By linking model behavior to the extraction of physical information, AI scaling can help us understand what models learn, assess how effectively they use experimental data, and guide the development of methods for scientific data analysis.

\section*{Acknowledgments}
We thank the Computing Center at the Institute of High Energy Physics, Chinese Academy of Sciences, for providing the computational resources used in this study.

\clearpage
\appendix
\begingroup
\color{fitink}
\captionsetup[figure]{font={small,color=fitink},skip=5pt}

\section{Individual exponential fits}
\label{app:exponential-fits}
\setlength{\intextsep}{0pt}
\begin{figure}[H]
\centering
\includegraphics[width=\textwidth]{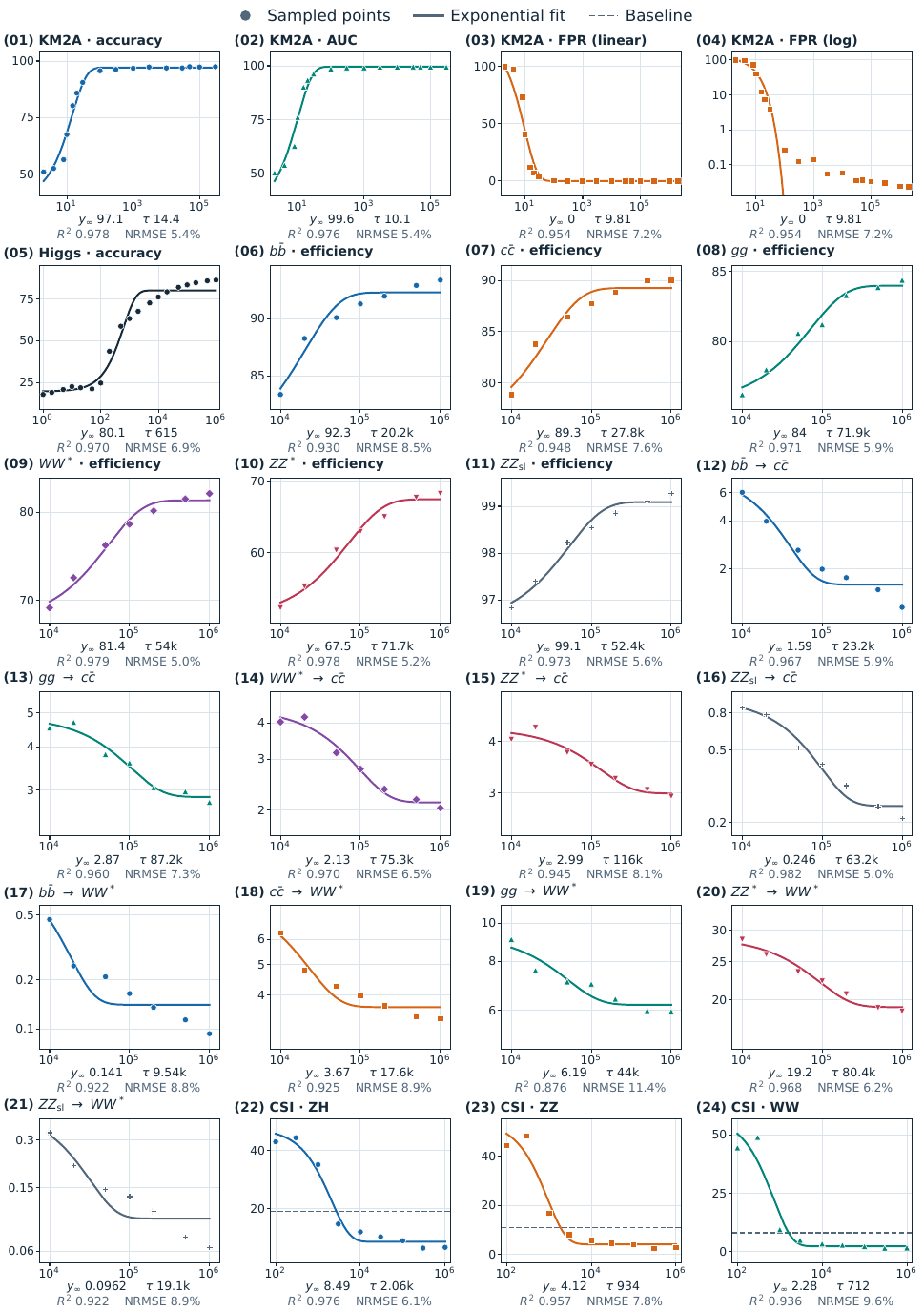}
\caption{Exponential fits (1 of 2) versus the number of training events for KM2A (01--04), Higgs classification (05--21, Fig.~6 of Ref.~\cite{holistic}), and CSI (22--24, Fig.~3B of Ref.~\cite{acsi}). Panels 04 and 12--21 use logarithmic vertical axes.}
\label{fig:fits-atlas-1}
\end{figure}
\clearpage

\begin{figure}[H]
\centering
\includegraphics[width=\textwidth]{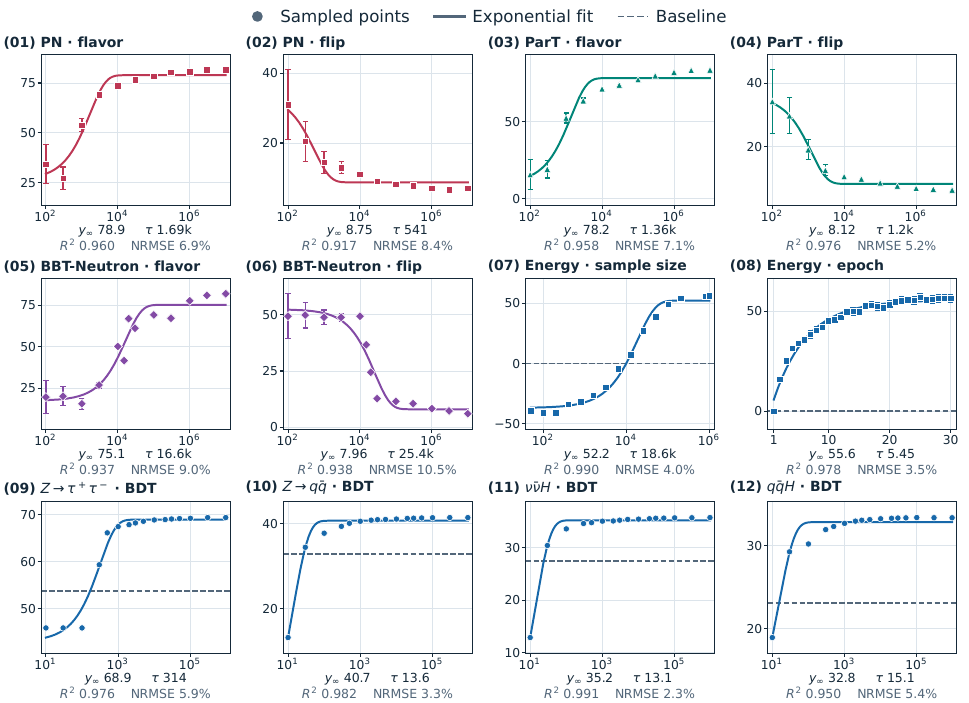}
\caption{Exponential fits (2 of 2). Panels 01--06 show charm-tagging efficiency and charge-flip rate versus training jets from Figs.~4(b) and 5(b) of Ref.~\cite{bbt}. Panels 07 and 08 show resolution gain versus training events and epoch, respectively, from Fig.~6 of Ref.~\cite{hreg}. Panels 09--12 show fits to the four BDT curves in Figure~\ref{fig:fltt-scaling}(a)--(d), respectively. The observable is the product of neutral-pion efficiency and purity on the validation sample, plotted against the number of training events for $Z\to\tau^+\tau^-$, $Z\to q\bar q$, $\nu\bar\nu H$, and $q\bar q H$ (Fig.~7 of Ref.~\cite{pi0}).}
\label{fig:fits-atlas-2}
\end{figure}

\medskip
Figures~\ref{fig:fits-atlas-1} and~\ref{fig:fits-atlas-2} show all 35 fits of Eq.~\ref{eq:exponential-slice} in 36 panels. Panels 03 and 04 of Figure~\ref{fig:fits-atlas-1} show the same proton FPR fit on different vertical scales.
In the same figure, panels 12--21 show the misclassification rates for the Higgs benchmark and panels 22--24 show misclassified energy fractions.

In both figures, the vertical axes and $y_\infty$ are in percent, $\tau$ has the units of the horizontal axis, and the suffix \textup{k} denotes thousands. NRMSE is the root-mean-square residual divided by the observed range. Each fit spans the full sampled interval. The dashed baselines and interpolated points used to draw the learning curves do not enter the fits.

\bigskip
\begin{table}[H]
\centering
\captionsetup{font={small,color=fitink},skip=6pt}
\caption{Fit quality by benchmark. The figure numbers refer to the main text. The point count gives the number of sampled values used in the fits. The last row reports the total counts and the medians across all 35 curves, giving each curve equal weight.}
\label{tab:fit-quality}
\small
\setlength{\tabcolsep}{4pt}
\renewcommand{\arraystretch}{1.16}
\begin{tabular*}{\textwidth}{@{\extracolsep{\fill}}lcrrrr@{}}
\toprule
Benchmark & Figure & Curves & Points & Median $R^2$ & Median NRMSE [\%] \\
\midrule
LHAASO-KM2A & \ref{fig:lhaaso} & 3 & 50 & 0.976 & 5.4 \\
Holistic Higgs & \ref{fig:holistic} & 17 & 131 & 0.967 & 6.9 \\
Jet origin & \ref{fig:joi} & 6 & 70 & 0.948 & 7.8 \\
Color singlet & \ref{fig:csi} & 3 & 27 & 0.957 & 7.8 \\
$\pi^0$ pairing (BDT) & \ref{fig:fltt-scaling} & 4 & 64 & 0.979 & 4.3 \\
Hadron energy & \ref{fig:regression} & 2 & 45 & 0.984 & 3.7 \\
\midrule
\textbf{All benchmarks} &  & 35 & 387 & 0.967 & 6.5 \\
\bottomrule
\end{tabular*}
\end{table}

\endgroup
\end{document}